\documentclass{aa}

\usepackage{graphicx}
\usepackage{txfonts}
\usepackage{amsmath}
\usepackage{xurl}
\usepackage{hyperref}
\usepackage{booktabs}
\usepackage{xcolor}

\begin{document}

\title{The Halo Occupation Distribution of X-ray AGNs from eROSITA and the DESI Legacy Imaging Surveys}
\titlerunning{eRASS1 X-ray AGN HOD}


\author{
Thomas George P.\inst{1}\thanks{\email{phd2401121006@iiti.ac.in}}
\and
Priyanka Singh\inst{1}
\and
Subhabrata Majumdar\inst{2}
\and
Alexandre Refregier\inst{3}
}


\institute{
Indian Institute of Technology Indore,
Simrol, Madhya Pradesh 453552, India
\and
Tata Institute of Fundamental Research,
Mumbai 400005, India
\and
Institute for Astronomy,
Department of Physics,
ETH Zürich,
Wolfgang-Pauli-Strasse 27,
CH-8093 Zürich,
Switzerland
}


\date{Received XXX; accepted YYY}


\abstract{

Active galactic nuclei (AGNs) are key drivers of galaxy evolution through their radiative and mechanical feedback, making the identification of their host halos essential. Using the Halo Occupation Distribution, we constrain the X-ray AGN--halo connection, exploiting the first eROSITA All-Sky Survey data release (eRASS1), which provides a large sample of X-ray AGNs with optical/IR counterparts. We measure the angular clustering of flux-limited ($S_{X} \geq 5 \times 10^{-14}\ \mathrm{erg\ cm^{-2}\ s^{-1}}$, 0.5--2.0\,keV band) AGNs at $0.05<z<0.35$ by cross-correlating them with the DESI Legacy Imaging Surveys Data Release 10 (LS10) photometric galaxy sample using an angular power spectrum approach, together with the AGN auto-correlation. We jointly fit the AGN auto-power spectrum and the AGN--galaxy cross-power spectrum with a single, shared, three-parameter AGN HOD, with the galaxy HOD held fixed. Fit to the joint data yields a shallow satellite slope ($\alpha_{\rm sat} = 0.53^{+0.12}_{-0.14}$) and a corresponding substantial satellite fraction ($f_{\rm sat} \sim 34\%$). The estimated bias $b_{\rm AGN}(z=0.226) = 1.40\pm0.03$ implies that X-ray AGNs reside in moderately massive halos, consistent with previous clustering studies. These results provide robust constraints on the halo occupation of X-ray AGNs from a uniquely large X-ray sample. \\\

}



\maketitle


\section{Introduction}

Observations suggest that most massive galaxies host a supermassive black hole at their center \citep{Kormendy2013}. When these supermassive black holes actively accrete matter and cause energetic outflows, they are called active galactic nuclei (AGNs). Such outflows can redistribute the baryonic material from the interstellar medium (ISM) into the circumgalactic medium (CGM) surrounding the host galaxy. Since a significant fraction of a galaxy's baryons reside in the CGM, understanding these feedback processes is crucial for constraining models of galaxy evolution. \citep{Harrison17}. 

The hot phase of the CGM can be probed through its diffuse X-ray emissions \citep{Chen26}. However, AGNs are also among the brightest sources in the X-ray sky owing to the high-energy processes associated with accretion onto supermassive black holes. Consequently, in studies of diffuse X-ray-emitting gas, AGNs constitute a significant source of contamination and must be identified and masked from the data \citep{Brandt15}. A statistical framework which connects the X-ray AGNs population to their host dark matter halos is therefore essential to understand AGN feedback, interpret AGN clustering, and accurately model the contamination due to unresolved AGNs in diffuse X-ray studies \citep{Miyaji11,Richardson13}.
        
Halo Occupation Distribution (HOD) analysis provides such a statistical framework describing how AGNs populate dark matter halos as a function of halo mass. The clustering of X-ray selected AGNs has been investigated across a range of X-ray surveys, from pencil beam surveys to wide-area surveys.  Studies in deep fields such as COSMOS \citep[e.g.,][]{Leauthaud15, Ikeda25}, the Chandra Deep Fields North and South, the Extended Groth Strip, and Bo\"otes \citep{Aird15} have provided measurements of AGN clustering over relatively small areas and across different redshift ranges. Complementary studies based on wider-area surveys, including the eROSITA Final Equatorial Depth Survey \citep[eFEDS;][]{Comparat23} and the ROSAT All-Sky Survey \citep[RASS;][]{Miyaji11, Krumpe15, Krumpe23}, have provided constraints on halo occupation of X-ray selected AGNs. These studies have included diverse AGN populations, including broad-line AGNs, and have demonstrated the usefulness of clustering measurements and cross-correlations with galaxy samples for constraining the dark matter halos that host AGNs and their halo occupation.

While previous X-ray AGN clustering studies have provided fundamental insights into SMBH host environments, they were largely constrained by a fundamental trade-off: deep, small-area surveys (e.g., using Chandra or XMM-Newton) suffered from severe cosmic variance on large scales , whereas previous wide-area surveys (e.g., ROSAT) were limited by low sensitivity and restricted to local, exceptionally bright sources.

The eROSITA (extended Roentgen Survey with an Imaging Telescope Array) All-Sky Survey (eRASS1) provides an unprecedented wide-field, highly sensitive X-ray view of the sky. eRASS1 has detected millions of X-ray point sources and offers an unbiased census of accreting SMBHs across a wide range of redshifts (e.g., \citep{Salvato25}; \citep{Merloni24}). Concurrently, the Dark Energy Spectroscopic Instrument Legacy Imaging Surveys Data Release 10 (LS10) provides deep, multi-band optical ($g,r,z$) and infrared photometry covering over 14,000 square degrees, and has detected millions of optical galaxies \citep{Dey19}. Cross-correlating the X-ray AGN sample from eRASS1 with the dense optical galaxy catalog from LS10 provides a powerful statistical probe to measure the clustering of these sources with high signal-to-noise ratio. 

Most of the earlier works use two point correlation function or angular correlation function (2PCF) approach to study the AGN-galaxy correlations. Since eRASS1-LS10 cross-correlations provide a large sample of tracers, in this work, we follow an angular power spectrum ($C_\ell$) approach to study the clustering. In 2PCF, the measurements at different angular separations are strongly correlated. Thanks to tools like \textsc{NaMaster}, we can decouple 
the $\ell$ modes of the angular power spectrum measurements to remove the effects of survey geometry using a pseudo-$C_\ell$ approach (\cite{Alonso2019}).

This paper is organized as follows. In Section~\ref{sec: Data}, we describe the datasets used in this work, detailing the selection criteria for the eRASS1 X-ray AGN sample and the optical/infrared galaxy catalog from LS10. Section~\ref{sec: methodology} presents the methodology, including the mathematical framework for calculating the angular power spectra, covariance estimation, and the implementation of Halo Occupation Distribution (HOD) modeling. In Section~\ref{sec: results}, we report our main results, highlighting the measured cross-correlation signals, inferred linear bias, satellite fraction and AGN duty cycle. Section~\ref{sec: Discussion} provides a discussion of our findings in the context of previous AGN clustering studies. Finally, Section~\ref{sec: conclusion} summarizes our key conclusions.

\section{Data}
\label{sec: Data}
\subsection{eROSITA/eRASS1 AGN counterparts in LS10}
\label{sec: eRASS_AGN_sample_def}
We utilize the X-ray AGNs detected in the first All-Sky Survey (eRASS1) data release of the eROSITA instrument aboard the Spectrum-Roentgen-Gamma (SRG) observatory \citep{Predehl21}. Although eRASS1 provides deep imaging of the soft X-ray sky, the relatively large position uncertainties of eROSITA point sources ($\sim 4.5^{\prime\prime}$) can result in multiple potential counterparts at other wavelengths. Identifying the correct counterparts therefore requires a multi-wavelength approach that combines information from different surveys. To this end, we adopt the counterpart identification and multi-wavelength classification presented by \cite{Salvato25}. Particularly, we use their 'Sample 3' which contains high purity (\>90\%), extragalactic, optical counterparts identified in the tenth data release of the Legacy Survey Imaging of the Dark Energy Spectroscopic Instrument (LS10) with an X-ray detection threshold of \texttt{DET\_LIKE\_0 $\geq 7.0$}. Such a high detection threshold is chosen to avoid spurious detections. The catalog includes spectroscopic redshifts for the source when available, while photometric redshifts are provided otherwise. Since we use the first data release of eROSITA All Sky Survey which covers the western hemisphere ($\sim13000 \ \rm deg^2$), it includes nearby and extended sources, such as local galaxies, whose large angular sizes can compromise optical photometry and counterpart matching. We use the \texttt{HECATE} flag provided in the catalog to exclude these sources which are included in Heraklion Extragalactic CATaloguE \citep{Kovlakas21}.

The theoretical formalism described in the later sections of this paper relies on intrinsic X-ray flux with absorption effects removed. Because the eRASS1 AGN counterpart catalog does not provide intrinsic fluxes, we derive these independently. We first isolate the eRASS1 AGNs using their unique identifiers (\texttt{ID\_SRC}) and corresponding sky tiles (\texttt{SKYTILE}), and cross-match them with the eRASS1 Main Catalog (\cite{Merloni24}) to extract the observed fluxes in the 0.5-2 keV soft band. Using the source coordinates, we determine the Galactic neutral hydrogen column densities($N_H$) from the HI4PI all-sky survey (\cite{HI4PI}), accessed using the \texttt{gdpyc}\footnote{\url{https://gdpyc.readthedocs.io/en/latest/}} framework. We then simulate the X-ray spectra in \textsc{XSPEC} utilizing the \texttt{TBabs*powerlaw} model with a fixed photon index of $\Gamma =2$. By evaluating this model over a grid of $N_H$ values, we derive $N_H$ dependent energy conversion factors(ECF) to convert the observed, attenuated fluxes into true intrinsic fluxes. 

\begin{figure}
    \centering
    \includegraphics[width=\columnwidth]{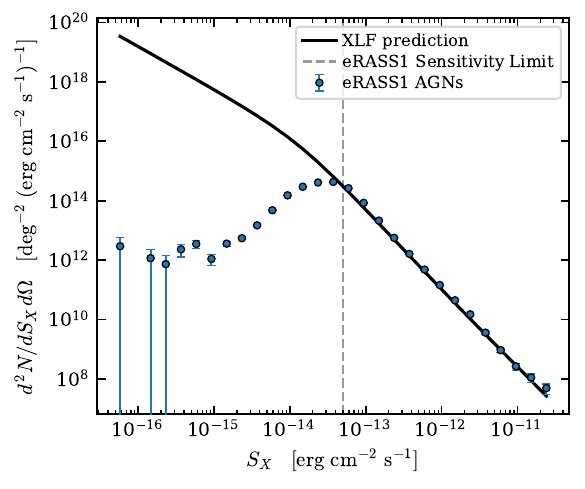}
    \caption{The differential number count of X-ray AGNs observed in our eRASS1 AGN sample (blue circles) plotted against the theoretical predictions from LADE XLF (solid black curve). The vertical dashed gray line denotes the eRASS1 sensitivity limit at $S_X =5 \times 10^{-14} \, \mathrm{erg} \, \mathrm{cm}^{-2} \, \mathrm{s}^{-1}$.}
    \label{fig:Differential_Counts}
\end{figure}

We apply a redshift cut of $0.05<z<0.35$ on the AGN sample such that it matches the LS10 galaxy tracer sample that we use for cross-correlations. Apart from the redshift cut, a lower flux cut is also applied, corresponding to the eRASS1 survey sensitivity. We verify this flux cut by comparing the differential number counts ($d^2N/dS d\Omega$) against the AGN X-ray Luminosity Function predictions(specifically the LADE model from \cite{Aird15}) to ensure selection completeness (Fig.~\ref{fig:Differential_Counts}).

Finally, to perform the cross-correlation, we restrict our sample to the overlapping sky area between the two surveys. Applying this common footprint as a mask removes sources outside the joint survey region, yielding a final clean sample of 28,128 AGNs for our analysis.

\subsection{LS10 Galaxy Sample}
\label{sec: DESI_galaxy_sample_def}
For cross-correlations with galaxies, we utilize the galaxy sample built from LS10. Specifically, we use the volume-limited, stellar-mass selected galaxy sample constructed by \cite{Comparat25}. To construct this sample, they selected a flux-limited sample of low-redshift galaxies using the DESI Bright Galaxy Survey(BGS) target selection algorithm \citep{Hahn2023}, applying a magnitude cut of $13 < r_{AB}<19.5$ to obtain a set of BGS-like galaxies. Among the nine galaxy samples provided in their work\footnote{\url{https://zenodo.org/records/15111974}}, we use the sample with stellar masses in the range $11.0 < \log(M_\star/M_\odot)<12.0$. This sample choice ensures that we cover a reasonable cosmological volume and maintain a large enough sample of overlapping X-ray AGNs to perform cross-correlation analysis. Furthermore, \cite{Comparat25} reports an excellent completeness level of $97.6 \% \pm1.3\%$ for this sample, which can minimize the statistical uncertainties in the later calculations. They also show that the associated photometric redshifts are highly reliable, with a bias of 0.15\% and a scatter of 3\%.

\subsection{Survey Mask \& eRASS1 Exposure Map}
\label{sec:mask_exposure}
It is important to consider the spatial overlap between the two datasets (eRASS1 AGN and LS10 galaxies) in order to perform cross-correlation analysis. We construct the survey mask by converting the Right Ascension (RA) and Declination (Dec) of the sources to spherical coordinates ($\theta$,$\phi$) and projecting them onto a \textsc{HEALPix} \footnote{\url{http://healpix.sourceforge.net}}
map \citep{Gorski2005} using the \texttt{healpy} package \citep{Zonca2019}. Initially, we build the mask with a lower-resolution ($N_\mathrm{side} = 128$) to account for the broad survey geometry, and then upgrade it to a higher-resolution map($N_\mathrm{side}=1024$). Such an up-gradation is done to match the resolution of the AGN and galaxy overdensity maps to be used later in the analysis. To create a binary footprint for each dataset, we assign the value 1 to pixels within the survey area and 0 to pixels outside the survey area. We apply this procedure to both, eRASS1 and LS10 datasets independently, then compute the intersection of the two maps to obtain the common footprint, which we use as the survey mask in the later calculations.

\begin{figure}
    \centering
    \includegraphics[width=\linewidth]{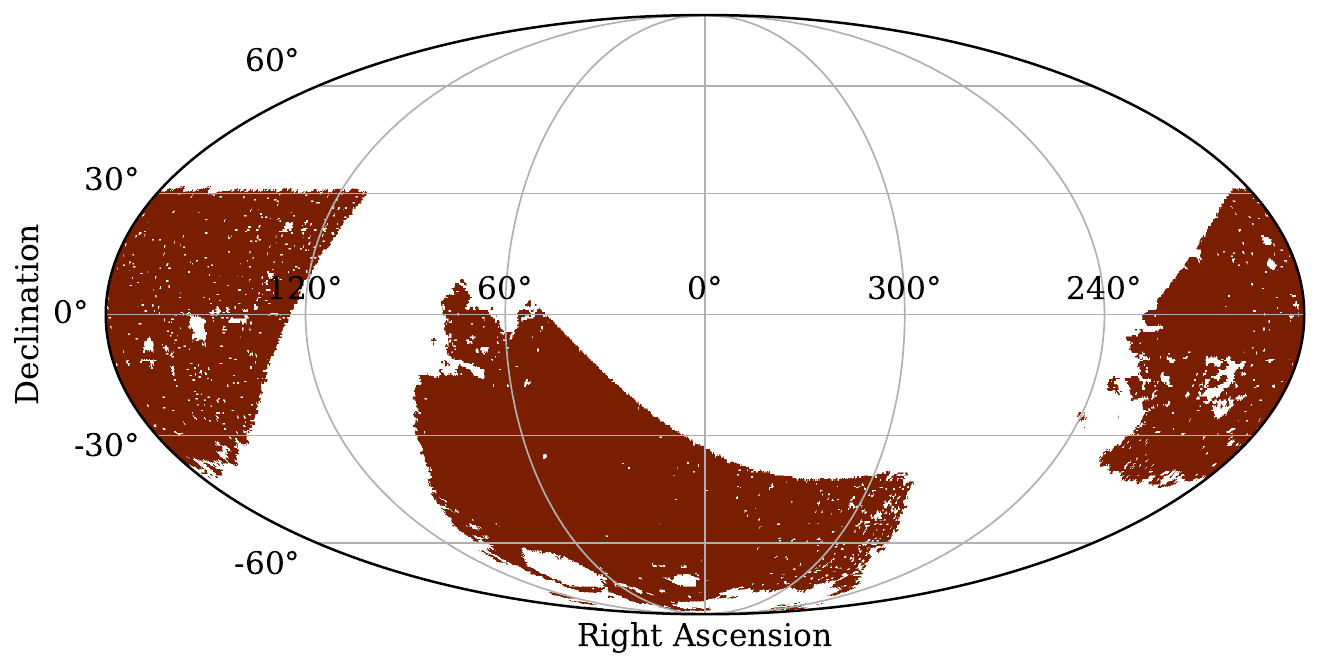}
    \caption{HEALPix representation of the overlapping sky coverage of the eROSITA and LS10 at \textsc{NSIDE = 1024}. The shaded region indicates pixels within the common survey footprint in equatorial (J2000) coordinates.}
    \label{fig:placeholder}
\end{figure}

Due to the eROSITA scanning strategy, some regions (e.g., the poles) of the celestial sphere are exposed for longer times than other regions. An exposure map provides information about how long a region of the sky is exposed. To construct the exposure map for eRASS1, we use \texttt{eSASS} software \citep{Brunner2022} and follow the steps mentioned in Section 2.1 of \cite{Lau2025}. The eROSITA data processing framework divides the sky into 2447 tiles, and the exposure map generated using \texttt{eSASS} is computed for each tile separately. We stitch these maps with $N_\mathrm{side}=1024$ in Hierarchical Progressive Surveys (HiPS) format using a modified version of eROSITA-specific HiPS generation code\footnote{\url{https://github.com/jeremysanders/ero_hips_gen}} and then convert it to \textsc{HEALPix} format\footnote{\url{https://gist.github.com/tboch/f68cd1bb1529d8ac12184b40e54ba692}}

\section{Methodology}
\label{sec: methodology}
\subsection{Clustering Measurements}
\label{sec: cross-measurements}
A scalar field (or signal) defined on a sphere can be expanded in terms of spherical harmonics. The covariance of the harmonic coefficients of two fields contains information about the cross-correlation between them. Under statistical isotropy, this covariance is given by
\begin{equation}\label{eq:power_spec_defn}
\langle a^{A}_{\ell m} a^{*B}_{\ell^\prime m^{\prime}}\rangle = \delta_{\ell \ell^\prime} \delta_{m m^\prime} C^{A,B}_\ell
\end{equation}
where $a^{A}_{\ell m}$ and $a^{B}_{\ell m}$ are the spherical harmonic coefficients of the two fields, and $C^{A,B}_\ell$ is the angular cross-power spectrum.

In practice, we do partial sky or cut sky analysis, where the survey mask breaks the orthogonality of the spherical harmonics and causes coupling between different multipoles. As a result, the measured pseudo-$C_\ell$ at a given multipole recieves contributions from a range of true multipoles, instead of probing a single $C_\ell$. 
We estimate the angular cross-correlation power spectrum between eRASS1 AGNs and LS10 galaxies using the pseudo-$C_\ell$ framework implemented in the \textsc{NaMaster} code \citep{Alonso2019} which accounts for the mode coupling induced by the survey mask. The eRASS1-LS10 common footprint (survey mask) has sharp edges, which can also enhance the mode coupling. To avoid this, we smooth the joint binary footprint using \texttt{C1} mask apodization scheme with an apodization scale of $0.5^\circ$.

Next, we compute two spin-0 fields that represent the overdensities of eRASS1 AGNs and LS10 galaxies using the \texttt{NmtField} object. For a given \textsc{HEALPix} pixel $i$, the overdensity field is given by,
\begin{equation}\label{Eq:Overdensity}
    \delta_i = \frac{n_i - \bar{n}}{\bar{n}},
\end{equation}
where $n_i$ is the number of sources observed in pixel $i$ and $\bar{n}$ is the mean number of sources per pixel computed over the unmasked region of the binary mask. To clean our signal effectively, we reduce the impact of known observational contaminants. In order to accomplish this, we construct the fields using linear deprojection templates. We provide the normalized eROSITA exposure map as the template for the AGN field to account for survey depth variations. However, we use the AllWISE stellar density map \citep{Wright2010} and the Galactic neutral hydrogen ($N_\mathrm{H}$) column density map from the HI4PI survey \citep{HI4PI} to eliminate foreground systematics of the galaxy field. Furthermore, to correct for the blurring caused by the point spread function (PSF) of the eROSITA telescope, we pass a Gaussian beam corresponding to the eROSITA PSF ($\sim 25.7^{\prime\prime}$) along with the pixel window function to compensate for the pixelization, to the \texttt{NmtField} object. Finally, using the constructed fields, we compute the pseudo-$C_\ell$s corresponding to AGN and galaxy auto-correlations, as well as the AGN-galaxy cross-correlation.

For the AGN and galaxy auto-power spectra, we account for the contribution from the discrete sampling of the tracer populations by subtracting the Poisson shot-noise term from the measured auto-power spectra. The shot-noise contribution is given by,
\begin{equation}\label{eq:shot_noise}
    C^{\rm shot}_{\ell,X}
    =
    \frac{1}{\bar{\Sigma}_{X}},
    \qquad X\in\{\rm AGN,Gal\},
\end{equation}
where \(\bar{\Sigma}_{X}\) is the mean angular number density of tracer \(X\), expressed in units of objects per steradian. Thus, the shot-noise contributions for the AGN and galaxy samples are,
\begin{equation}
    C^{\rm shot}_{\ell,\rm AGN}
    =
    \frac{1}{\bar{\Sigma}_{\rm AGN}},
    \qquad
    C^{\rm shot}_{\ell,\rm Gal}
    =
    \frac{1}{\bar{\Sigma}_{\rm Gal}}.
\end{equation}
For Poisson sampling, the shot-noise contribution is independent of multipole $\ell$ and therefore corresponds to a white-noise component. We subtract the corresponding shot-noise contribution from the measured AGN and galaxy auto-power spectra. No shot-noise subtraction is applied to the AGN--galaxy cross-power spectrum. Shot noise arises from the self-pair term of a discrete tracer, in which each object is correlated with itself. In the cross-spectrum, this term is non-zero only for objects present in both samples. We assume that the AGN and galaxy samples have no sources in common, so the cross-spectrum has no Poisson self-term and its expectation value is unaffected by shot noise. Any residual overlap would induce a small positive cross-shot-noise term, $N_\ell^{\rm AG} = N_{\rm AG}/(\bar{n}_{\rm A}\bar{n}_{\rm G})$, which we neglect.

Although we apodize our survey footprint before using it as mask and account for effects of pixelization and the instrumental beam, the incomplete sky coverage still induces mode mixing in the measured pseudo-$C_\ell$. The resulting coupling between harmonic modes is encoded in the mode-coupling matrix. In \textsc{NaMaster}, this matrix is computed and stored in \texttt{NmtWorkspace} object, which is later used to decouple the pseudo-$C_\ell$ estimates and recover the underlying angular power spectrum. 

To construct the \texttt{NmtWorkspace}, we need to provide a binning scheme. In this work, we use multipoles in the range $10 <\ell <3072 $ (i.e., $3 \times \mathrm{NSIDE}$). We divide this $\ell$ range into 18 logarithmic bins using the \texttt{NmtBin} object.

Using the \texttt{NmtWorkspace} constructed with the fields and the binning scheme, we estimate the decoupled $C_\ell$s from the precomputed pseudo-$C_\ell$s. The \texttt{NmtBin} object gives the effective $\ell$ (binned earlier). Finally, we utilize the decoupled auto- and cross-power spectra to compute the analytical Gaussian covariance for our cross-correlation and auto-correlation measurements (Equation~\ref{Eq:GaussianCov_AGN_Gal},~\ref{Eq:GaussianCov_AGN_AGN}).
\begin{equation}
\label{Eq:GaussianCov_AGN_Gal}
\sigma^2_{C_\ell^{\mathrm{AGN, Gal}}}
=
\frac{
(C_\ell^{\mathrm{AGN, Gal}})^2
+
C_\ell^{\mathrm{AGN, AGN}} C_\ell^{\mathrm{Gal, Gal}}
}{
(2\ell+1)\Delta\ell f_{\rm sky}
}
\end{equation}

\begin{equation}
\label{Eq:GaussianCov_AGN_AGN}
\sigma^2_{C_\ell^{\mathrm{AGN, AGN}}}
=
\frac{
2
}{
(2\ell+1)\Delta\ell f_{\rm sky}
}(C_\ell^{\mathrm{AGN, AGN}})^2
\end{equation}
where $C_\ell^{\mathrm{AGN, Gal}}$ is the binned cross-power spectrum, while $C_\ell^{\mathrm{AGN, AGN}}$ and $C_\ell^{\mathrm{Gal, Gal}}$ are the binned auto-power spectra of the AGNs and galaxies, respectively. $\ell$ in the denominator denotes the bin centers and $\Delta \ell$ denotes corresponding the bin widths. $f_{\rm sky}$ is the fractional sky coverage. For the apodized mask used in this work, we obtain an effective fractional sky coverage of $f_{\rm sky} \sim 24.7\%$.

\subsection{Modeling the auto-- and cross--correlations}
\label{sec: Model_cross}

For the theoretical modeling part, we follow the formalism for angular power spectrum calculations described in \cite{Singh2017}, with modifications to account for cross-correlation with galaxies. The angular cross-correlation power spectrum of X-ray AGNs and optical galaxies quantifies the spatial clustering of these sources relative to each other. 

The sources within a dark matter halo cluster differently compared to the sources in different haloes. To account for this, we follow the halo model framework\citep{Asgari23}. The angular power spectrum contribution due to clustering of sources within the same halo is modeled as \textit{one-halo term}. In contrast, the contribution due to clustering between sources in different haloes is modeled as \textit{two-halo term}. Hence, the total angular auto/cross-correlation power spectrum is the sum of \textit{one-halo term} and \textit{two-halo term} as shown below,
\begin{equation} \label{eq:total_ps}
    C^{\rm X,Y}_\ell = C^{\rm X,Y}_{\ell,2h}+ C^{\rm X,Y}_{\ell,1h}, \hspace{20pt} \rm X,Y\in \{\rm AGN, Gal\} 
\end{equation}
Under the Limber approximation, the angular cross-power spectrum between X-ray AGNs and optical galaxies as well as the AGN auto-power spectrum are obtained by projecting the three-dimensional auto/cross-power spectrum along the line of sight as follows,
\begin{equation}\label{eq:AGN_ps_defn}
C_\ell^{\rm X,Y} =\int dz\,\frac{dV}{dz d\Omega}\,W_{\rm X}(z)\,W_{\rm Y}(z)\,P_{\rm X,Y}\left(k=\frac{\ell}{\chi(z)},z\right), 
\end{equation}
where $dV/dzd\Omega$ is the differential comoving volume, $W_{\rm X}$ and $W_{\rm Y}$ are redshift kernels of tracers X and Y, respectively, $\chi(z)$ is the comoving distance, and $P_{\rm X,Y}(k,z)$ is their corresponding three-dimensional auto- or cross-power spectrum.

For the AGN kernel, we use the normalized redshift distribution of eRASS1 AGNs calculated using the AGN X-ray luminosity function as,
\begin{equation}\label{eq: AGN_kernel}
    W_{\rm AGN} (z) = \frac{1}{\bar{N}} \frac{dV}{dzd\Omega} \int \frac{\phi_{\rm AGN}(L_X,z)}{S_X\ln 10} dS_X,
\end{equation}
where $\phi_{\rm AGN}$ is the Luminosity And Density Evolution (LADE) model of XLF Luminosity function \citep{Aird15}. $S_X$ is the observed X-ray flux in soft band ($0.5-2 \ \rm keV$) and $L_X$ is the rest frame ($2-10 ~\rm keV$) X-ray luminosity. Following Equation 4 of \cite{Singh2017}, these quantities are related by,
\begin{equation}
    L_X(S_X,z) = \frac{4 \pi d_L^2 S_X}{(1+z)^{2-\Gamma}} \frac{E^{2-\Gamma}_{\rm RF,max}-E^{2-\Gamma}_{\rm RF,min}}{E^{2-\Gamma}_{\rm obs,max}-E^{2-\Gamma}_{\rm obs,min}} ,
\end{equation}
where $d_L$ is the luminosity distance and $\Gamma$ is the photon index of the X-ray spectrum. The subscripts "RF" and "obs" denote the rest-frame and observed-frame energy bands, respectively.
The lower limit of the flux integration is chosen as the eRASS1 sensitivity limit (i.e, $5 \times 10^{-14}~\mathrm{erg~cm^{-2}~s^{-1}}$). $\bar{N}$ is the total mean number density of observed sources per unit solid angle calculated as,
\begin{equation} \label{eq: AGN_num_dens_xlf}
    \bar{N} = \int dz \frac{dV}{dzd\Omega} \int \frac{\phi_{\rm AGN}(L_X,z)}{S_X\ln 10} dS_X,
\end{equation}
where the limits of redshift integration are chosen to match those of the AGN and galaxy sample.

For the galaxy kernel, we spline the normalized redshift distribution of the LS10 galaxy sample itself, setting $W_{\rm Gal} = p(z) \equiv \frac{1}{N_{\rm total}}\frac{dN}{dz}$.

\subsubsection{Two-halo term}
\label{sec: two_halo}
As briefly discussed in the previous section, the two-halo term accounts for the clustering between sources residing in different haloes in the total angular power spectrum. The three-dimensional power spectra corresponding to the two-halo contributions are modeled as
\begin{equation}\label{eq: 2halo_ps}
P^{2h}_{\rm X,Y}(k,z)
=
P_{\rm lin}(k,z)
b_{\rm X}(z)
b_{\rm Y}(z),
\end{equation}
Here, $P_{\rm lin}(k,z)$ is the linear matter power spectrum, while $b_{\rm X}(z)$ and $b_{\rm Y}(z)$ denote the effective bias factors of the corresponding tracer populations. For the AGN--galaxy cross-power spectrum, Eq.~\ref{eq: 2halo_ps} reduces to
\begin{equation}
P^{2h}_{\rm AGN,Gal}(k,z)
=
P_{\rm lin}(k,z),
b_{\rm AGN}(z),
b_{\rm Gal}(z),
\end{equation}
whereas the AGN auto-power spectrum is given by
\begin{equation}
P^{2h}_{\rm AGN,AGN}(k,z)
=
P_{\rm lin}(k,z),
b_{\rm AGN}^2(z).
\end{equation}
The bias parameter quantifies the clustering of sources relative to the underlying dark matter distribution. We model this using the mean occupation function of the respective tracer population, the halo mass function, and halo bias, as follows,
\begin{equation}\label{eq: bias}
    b(z) = \frac{\int dM \,\frac{dn}{dM}\,b_h(M,z) \langle N(M)\rangle}{\bar{n}},
\end{equation}
where $\frac{dn}{dM}(M,z)$ is the halo mass function from \cite{Jenkins01}, $b_h(M,z)$ is the large scale halo bias from \cite{Tinker10} and $\bar{n}(z)$ represents the mean comoving number density of the respective tracer population(AGNs or galaxies), calculated as $\int dM \frac{dn}{dM} \langle N(M)\rangle$.

In this framework, we treat the mean occupation function $\langle N(M) \rangle$ of the two tracer samples independently. For LS10 galaxies, we use the four-parameter HOD model with parameter values fixed to the best-fits from \cite{Comparat25}, since the fit is obtained from the same tracer sample. For X-ray AGNs, one of the commonly used HOD parameterization is four-parameter model of \citet{Zheng05} (eg.\citet{Comparat23}).  In this work, we adopt the three-parameter model of \citet{Seo08}, recently used by \citet{Cordova26}, where the total mean occupation is the sum of central and satellite components, $\langle N_{\rm AGN}(M) \rangle =  \langle N_{\rm AGN,cen} \rangle +\langle N_{\rm AGN,sat} \rangle$. These are seperately parametrized as follows,
\begin{align}
    \langle N_{\mathrm{AGN,cen}} \rangle &= \exp \left(-\frac{M_{\mathrm{min}}}{M}\right) 
    \label{eq:AGN_HOD_central} \\
    \langle N_{\mathrm{AGN,sat}} \rangle &= \langle N_{\mathrm{AGN,cen}} \rangle \left(\frac{M}{M_1}\right)^{\alpha_{\mathrm{sat}}} 
    \label{eq:AGN_HOD_satellite}
\end{align}
where $M_{\rm min}$ is the minimum characteristic halo mass where a central AGN can be hosted. A halo of mass $M_{\rm min}$ has approximately 36.8\% probability of hosting a central AGN. The mean central occupation decreases exponentially for halo masses smaller than $M_{\rm min}$ and approaches unity at the massive end. $M_1$ is the typical halo mass which is required to host one satellite AGN and $\alpha_{\rm sat}$ is the power-law slope which determines how steeply the satellite AGN occupation increases at high mass haloes.

\subsubsection{One-halo term}
\label{sec: one-halo}
In contrast to the two-halo term, the one-halo term corresponds to the clustering of tracers within the same halo, dominating in the angular power spectrum at small angular scales (i.e., high $\ell$). Under the halo model framework, the three-dimensional one-halo contribution to the AGN--galaxy cross-power spectrum is modelled as
\begin{equation}\label{eq:one-halo_ps}
    P^{1h}_{\rm AGN,Gal}(k,z)
    =
    \int \mathrm{d}M\,
    \frac{\mathrm{d}n}{\mathrm{d}M}
    \frac{
    \mathcal{P}_{\rm cs}^{\rm AGN,Gal}(k,M,z)
    +
    \mathcal{P}_{\rm ss}^{\rm AGN,Gal}(k,M,z)
    }
    {\bar{n}_{\rm AGN}(z)\bar{n}_{\rm Gal}(z)},
\end{equation}
where $\mathcal{P}_{\rm cs}^{\rm AGN,Gal}$ represents the contribution from central--satellite pairs and $\mathcal{P}_{\rm ss}^{\rm AGN,Gal}$ accounts for satellite--satellite pairs within the same halo. The central--satellite contribution is given by
\begin{align}
    \mathcal{P}_{\rm cs}^{\rm AGN,Gal}(k,M,z)
    &=
    \langle N_{\rm cen,AGN} \rangle
    \langle N_{\rm sat,Gal} \rangle
    f_{\rm Gal}(k)
    \nonumber\\
    &\quad+
    \langle N_{\rm cen,Gal} \rangle
    \langle N_{\rm sat,AGN} \rangle
    f_{\rm AGN}(k),
\end{align}
while the satellite--satellite contribution is
\begin{equation}
    \mathcal{P}_{\rm ss}^{\rm AGN,Gal}(k,M,z)
    =
    \langle N_{\rm sat,AGN} \rangle
    \langle N_{\rm sat,Gal} \rangle
    f_{\rm AGN}(k)
    f_{\rm Gal}(k).
\end{equation}

For the AGN auto-power spectrum, the corresponding one-halo contribution is
\begin{equation}\label{eq:one-halo_AA}
\begin{aligned}
P^{1h}_{\rm AGN,AGN}(k,z)
&=
\int \mathrm{d}M\,
\frac{\mathrm{d}n}{\mathrm{d}M}
\frac{
\mathcal{P}_{\rm cs}^{\rm AGN,AGN}
+
\mathcal{P}_{\rm ss}^{\rm AGN,AGN}
}
{\bar{n}_{\rm AGN}^2(z)} .
\end{aligned}
\end{equation}
where the central--satellite contribution is
\begin{equation}
    \mathcal{P}_{\rm cs}^{\rm AGN,AGN}(k,M,z)
    =
    2
    \langle N_{\rm cen,AGN} \rangle
    \langle N_{\rm sat,AGN} \rangle
    f_{\rm AGN}(k),
\end{equation}
and the satellite--satellite contribution is
\begin{equation}
    \mathcal{P}_{\rm ss}^{\rm AGN,AGN}(k,M,z)
    =
    \langle N_{\rm sat,AGN} \rangle^2
    f_{\rm AGN}^2(k).
\end{equation}
We assume a Poisson distribution for the satellite AGN occupation, due to which the satellite--satellite contribution simplifies from $\langle N_{\rm sat,AGN}(M) (N_{\rm sat,AGN}(M)-1) \rangle$ to $\langle N_{\rm sat,AGN} (M) \rangle^2$. 
Here, $f_{\rm AGN}(k)$ and $f_{\rm Gal}(k)$ denote the Fourier transforms of the radial distributions of satellite AGNs and galaxies, respectively. We also assume that radial distribution of the satellite AGNs and galaxies follow the Navarro-Frenk-White \citep[NFW;][]{NFW97} profile. For galaxies, we adopt the halo mass concentration from \cite{Duffy08}. Meanwhile, following \citet{Singh2017}, we also assume that X-ray AGNs are more spatially concentrated than galaxies, adopting an NFW profile with a modified, higher-concentration relation given by,
\begin{equation}
c_{\rm AGN}(M,z) = \frac{32}{1+z}\left(\frac{M}{M_{\rm ch}}\right)^{-0.13},
\label{eq: AGN_concentration}
\end{equation}
where $M_{\rm ch}$ is defined as the characteristic nonlinear mass scale at which the root-mean-square linear density fluctuation reaches the critical overdensity. Such a higher concentration is motivated by previous studies that find AGNs to be more centrally concentrated than the underlying galaxy population \citep{Richardson13,Lin_Mohr07}. The normalized radial distribution of X-ray-selected AGNs, calculated using the concentration parameter defined in Equation \ref{eq: AGN_concentration}, is therefore steeper than that of galaxies, for which the concentration parameter from \citet{Duffy08} is adopted \citep{Singh2017}.

\subsection{Parameter Estimation and Derived Quantities}
\label{sec: param_estimation}

For auto-correlation and cross-correlation power spectra, assuming that the errors across different multipoles are uncorrelated, we compute the Gaussian log-likelihood with a Gaussian covariance. The resulting likelihood is given by,
\begin{equation}\label{eq: likelihood}
    \ln \mathcal{L} = -\frac{1}{2} \sum_{i} \left[ \frac{D_{\ell, i}^{\rm data} - D_{\ell, i}^{\rm model}}{\sigma_{D_{\ell, i}}} \right]^2,
\end{equation}
    Here, we express the angular power spectrum in its commonly used scaled form, $D_\ell \equiv \ell(\ell+1)C_\ell/2\pi$. $D_{\ell,i}^{\rm data}$ and $\sigma_{D_{\ell,i}}$ denote the angular cross- or auto-correlation power spectrum measured from the data and its corresponding $1\sigma$ uncertainty in the $i$-th bin, respectively. The uncertainties are estimated using Equations (\ref{Eq:GaussianCov_AGN_AGN}) and (\ref{Eq:GaussianCov_AGN_Gal}), while $D_{\ell,i}^{\rm model}$ represents the corresponding model prediction.

A joint--fit to both the AGN auto-correlation and AGN--galaxy cross-correlation power spectra, can provide complementary constraints on the model parameters and help reduce parameter degeneracies. In the joint analysis, we account for the covariance between the two measurements. Again, assuming Gaussian statistics, the covariance between two power spectra, $D_\ell^{XY}$ and $D_{\ell'}^{ZW}$, is given by
\begin{equation}
\mathrm{Cov}\left(D_\ell^{XY},D_{\ell'}^{ZW}\right)
=
\frac{\delta_{\ell\ell'}}{(2\ell+1)f_{\mathrm{sky}}}
\left[
D_\ell^{XZ}D_\ell^{YW}
+
D_\ell^{XW}D_\ell^{YZ}
\right],
\end{equation}
where $\delta_{\ell\ell'}$ is the Kronecker delta. We combine the two measurements into a single data vector,
\begin{equation}
\mathbf{D}^{\mathrm{data}} =
\begin{pmatrix}
\mathbf{D}_{\mathrm{data}}^{AA}\\[3pt]
\mathbf{D}_{\mathrm{data}}^{AG}
\end{pmatrix},
\qquad
\mathbf{D}^{\mathrm{model}}(\boldsymbol{\theta}) =
\begin{pmatrix}
\mathbf{D}_{\mathrm{model}}^{AA}(\boldsymbol{\theta})\\[3pt]
\mathbf{D}_{\mathrm{model}}^{AG}(\boldsymbol{\theta})
\end{pmatrix},
\end{equation}
where $AA$ and $AG$ denote the AGN auto-correlation and AGN--galaxy cross-correlation spectra, respectively. The residual vector is therefore
\begin{equation}
\Delta\mathbf{D}
=
\mathbf{D}^{\mathrm{data}}
-
\mathbf{D}^{\mathrm{model}}(\boldsymbol{\theta}),
\end{equation}
and the joint likelihood is
\begin{equation}
\ln\mathcal{L}_{\mathrm{joint}}(\boldsymbol{\theta})
=
-\frac{1}{2}
\Delta\mathbf{D}^{T}
C^{-1}
\Delta\mathbf{D},
\end{equation}
where $C$ is the full covariance matrix of the joint data vector.

To estimate the posterior distribution of the three X-ray AGN HOD parameters (i.e., $\log_{10} M_{\rm min},\log_{10} M_1,\alpha_{\rm sat}$), we use the affine-invariant Markov Chain Monte Carlo (MCMC) ensemble sampler \texttt{emcee} \citep{emcee13}.  We adopt wide uniform priors on the parameters: $\log_{10} M_{\rm min} \in [11,15] \log_{10} M_\odot,\ \log_{10} M_{\rm 1} \in [11,15]\log_{10} M_\odot,\ \alpha \in [0.1,3]$. 

To explore the parameter space, we deploy 100 walkers, each taking 5,000 steps. Such a chain length  is chosen to meet the convergence requirement of $N_{\rm steps} > 50\tau$ suggested by \cite{Goodman10}, where $\tau$ is the integrated autocorrelation time for each parameter. In the end, we remove the first $3 \times \max(\tau)$ steps for the burn-in period and combine the remaining steps to produce our final parameter constraints.

Other than the posterior distribution of X-ray AGN HOD parameters, we also estimate three derived parameters: satellite fraction, AGN bias and duty cycle of the X-ray AGNs for the eRASS1 AGN sample. We compute the fraction of satellites among the AGNs from the posterior distribution of AGN HOD parameters as follows,
\begin{equation}\label{eq: satellite_fraction}
    f_{\rm sat}(z) = \frac{\int dM \frac{dn}{dM}(M,z) \langle N_{\rm AGN,sat}(M)\rangle}{\int dM \frac{dn}{dM}(M,z) \langle N_{\rm AGN}(M)\rangle}
\end{equation}
whereas, the AGN bias is computed using Equation \ref{eq: bias}. 

Following \cite{Georgakakis19}, the mean occupation function includes a normalization factor $f_{\rm duty}$, which represents the average AGN duty cycle. Since this normalization cancels out while modeling the angular power spectrum, it cannot be constrained from our MCMC fits. Instead, we compute the duty cycle from our best-fit HOD parameters. We assume that the AGN duty cycle is given by the ratio of observed AGN number density  to the HOD prediction as follows,
\begin{equation}\label{eq: duty_cycle}
f_{\rm duty} = \frac{\bar{n}^{\rm obs}_{\rm AGN}}{\bar{n}^{\rm HOD}_{\rm AGN}},
\end{equation}

\section{Results}
\label{sec: results}
\subsection{Posterior distribution of AGN HOD parameters}

\label{sec:AGN_posterior_res}
\begin{figure*}[t]
    \centering
    \includegraphics[width=0.7\textwidth]{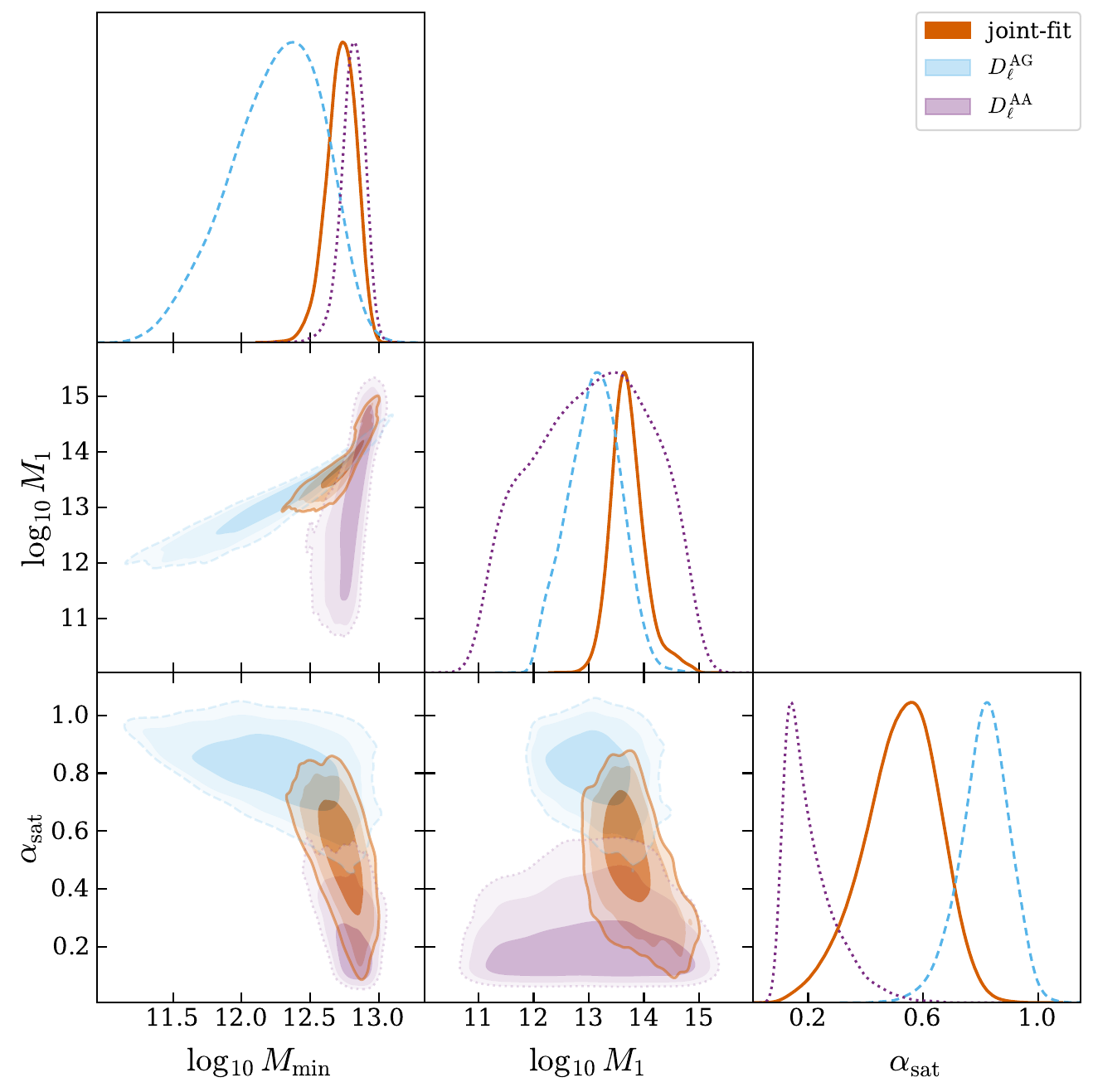}
    \caption{Posterior probability distributions and parameter constraints for the eRASS1 X-ray AGN HOD model. The panels on the diagonal show the 1D marginalized posteriors for the HOD parameters ($\log M_{\rm min}$, $\log M_{1}$, and $\alpha_{\rm sat}$). The off-diagonal panels display the 2D joint-posterior contours for the 68\%, 95\%, and 99\% credible regions. Constraints are shown for the joint-fit (solid), the AGN $\times$ galaxy cross-correlation (dashed), and the AGN auto-correlation (dotted).} 
    \label{fig:MCMC cross posterior}
\end{figure*}
\begin{figure*}
    \centering
    \includegraphics[width=\textwidth]{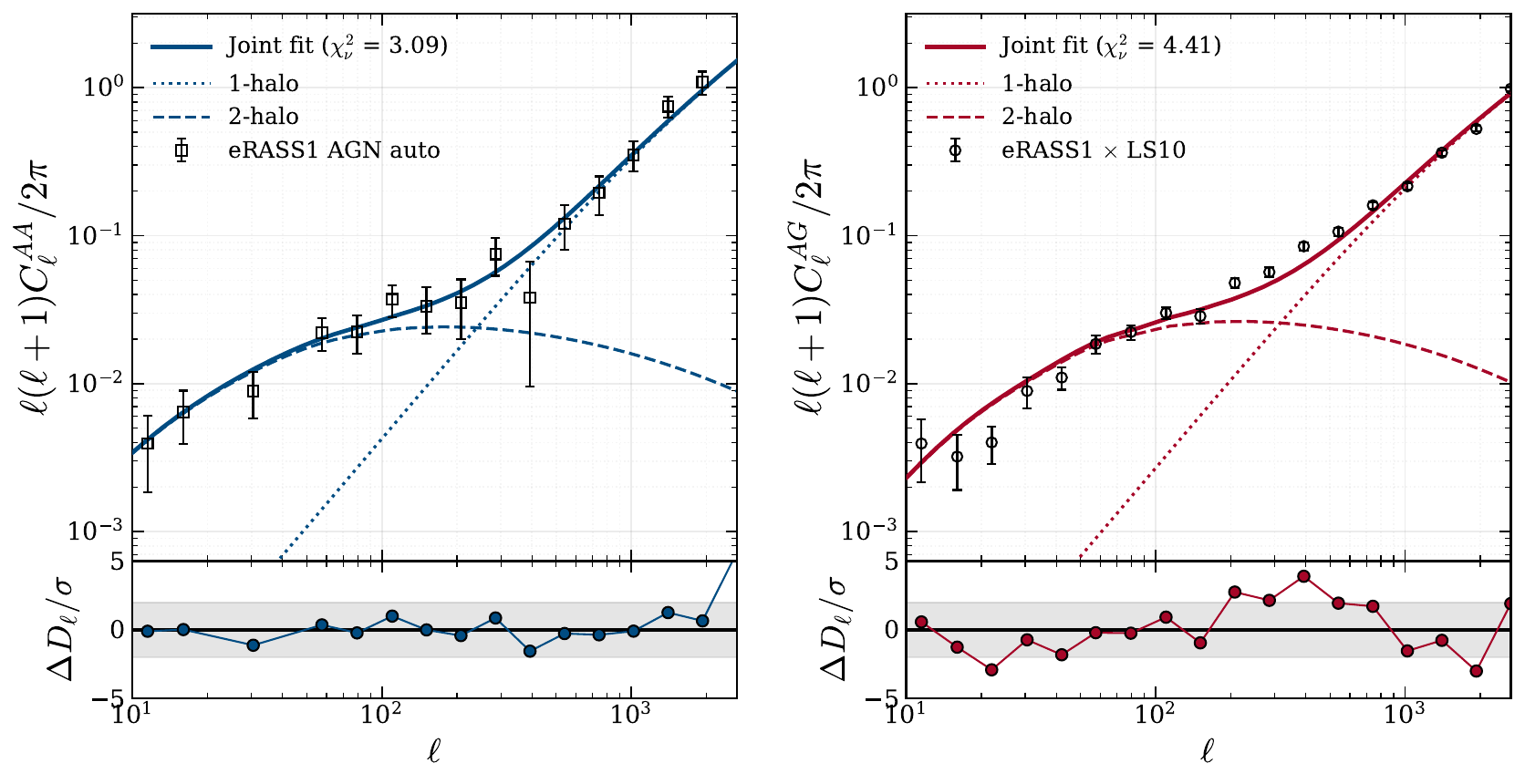}
    \caption{Joint halo-model fit to the eRASS1 AGN auto-correlation (\textit{left}) and the eRASS1~$\times$~LS10 galaxy cross-correlation (\textit{right}) angular power spectra.
    \textit{Top panels:} measured $D_\ell = \ell(\ell+1)C_\ell/2\pi$ (black points with $1\sigma$
    errors) and the best-fit model (solid lines; blue for the auto-correlation, crimson for the
    cross-correlation). Both curves are computed from a single AGN HOD, with parameters
    $\log M_{\min}$, $\log M_1$ and $\alpha_{\rm sat}$, fitted simultaneously
    to both data sets, while the galaxy HOD is held fixed. The one-halo (dotted) and two-halo
    (dashed) contributions are shown in the same colour as the corresponding total model.
    \textit{Bottom panels:} residuals, $(D_\ell^{\rm data} - D_\ell^{\rm model})/\sigma$, with the
    grey band marking $\pm2\sigma$.}
    \label{fig:ps_model_vs_data}
\end{figure*}

We present constraints on the three-parameter AGN HOD described in
Sect.~\ref{sec: Model_cross}, derived from X-ray AGN detected in the first eROSITA All-Sky Survey (eRASS1). Fig.~\ref{fig:MCMC cross posterior} shows the marginalized one- and two-dimensional posterior distributions from the joint fit to the eRASS1 AGN
auto-correlation and the eRASS1--LS10 cross-correlation, together with the individual posteriors. Table~\ref{tab:best-fit hod} lists the median and asymmetric $1\sigma$ credible intervals of the parameters, along with the derived quantities The curves in Fig.~\ref{fig:ps_model_vs_data} are computed from the posterior medians. The auto- and cross-correlation agree on $\log M_{\min}$ and $\log M_1$, but prefer different satellite slopes $\alpha_{\rm sat}$; the joint fit lies between them (see Sect.~\ref{sec: model_ps_vs_data}).

In addition, we share in the Appendix \ref{sec: AppendixA}, the posterior distribution of the four-parameter model mentioned in Section \ref{sec: Model_cross} and in Section \ref{sec: Discussion}, we present a comparison between the two parameterizations.

We find the characteristic minimum halo mass required to host a central AGN $(\log_{10} M_{\rm min})$ to be $12.73^{+0.10}_{-0.11}$ in log solar mass units, suggesting that the X-ray AGNs mostly reside in dark matter haloes with masses above $2 \times 10^{12} M_\odot$. The minimum halo mass required to host one satellite AGN, $\log_{10} M_{\rm 1}$, is constrained to be $13.68^{+0.32}{-0.26}$, which is approximately 0.95 dex higher than $\log{10} M_{\rm min}$, suggesting that satellite AGNs prefer to occupy more massive haloes. The satellite slope is $\alpha_{\rm sat}=0.53^{+0.12}_{-0.14}$, suggesting that the mean number of satellite AGNs increases sub-linearly with halo mass.

\begin{table}[]
    \centering
    \caption{Constraints on the AGN HOD parameters from the joint fit to the eRASS1 AGN auto-correlation and the eRASS1~$\times$~LS10 cross-correlation. Values are the posterior medians with the 68\% credible intervals. The lower rows list derived quantities, computed from the same posterior samples.}
    \begin{tabular}{ccc}
    \toprule
    Parameter & & Best-fit \\
    \midrule
    
    &\textit{HOD Model Parameters}& \\
    \midrule
    
    $\log_{10} M_{\rm min}\ [\log_{10} M_\odot]$
    && $12.73^{+0.10}_{-0.11}$ \\[2pt]
    
    $\log_{10} M_{1}\ [\log_{10} M_\odot]$
    && $13.68^{+0.32}_{-0.26}$ \\[2pt]
    
    $\alpha_{\rm sat}$
    && $0.53^{+0.12}_{-0.14}$ \\
    
    \midrule
    \textit{Derived Parameters} \\
    \midrule
    
    $f_{\rm sat}$
    && $0.34^{+0.06}_{-0.04}$\\[2pt]
    
    $b_{\rm AGN}$
    && $1.40^{+0.03}_{-0.03}$ \\[2pt]
    
    $f_{\rm duty}$
    && $0.014^{+0.006}_{-0.002}$ \\
    
    \bottomrule
\end{tabular}
    \label{tab:best-fit hod}
\end{table}

Among the three HOD parameters, $\log_{10}M_{\rm min}$ is the most tightly constrained. The posterior distribution of $M_{\rm min}$ is more tightly constrained by the auto-correlation than by the cross-correlation, due to the quadratic dependence of AGN bias in the auto-correlation power spectra. In contrast, $M_1$ is better constrained by the cross-correlation. This can be because the constraints on $M_1$ are mainly driven by the one-halo term, where AGN–galaxy pairs dominate the cross-correlation signal. Another possible reason is that the cross-correlation allows us to probe higher multipoles, as it is less affected by shot noise. The satellite slope $\alpha_{\rm sat}$ has the broadest posterior, because the auto- and cross-correlation prefer different values, and the joint solution lies between them. The parameters are partly degenerate: the satellite occupation depends on $(M/M_1)^{\alpha_{\rm sat}}$, so $\log_{10}M_1$ and $\alpha_{\rm sat}$ trade off, and the cross-correlation alone shows a strong correlation between $\log_{10}M_{\rm min}$ and $\log_{10}M_1$. Combining the two probes breaks much of this degeneracy.

\subsection{Mean Occupation Function}

\begin{figure}
    \centering
    \includegraphics[width=\linewidth]{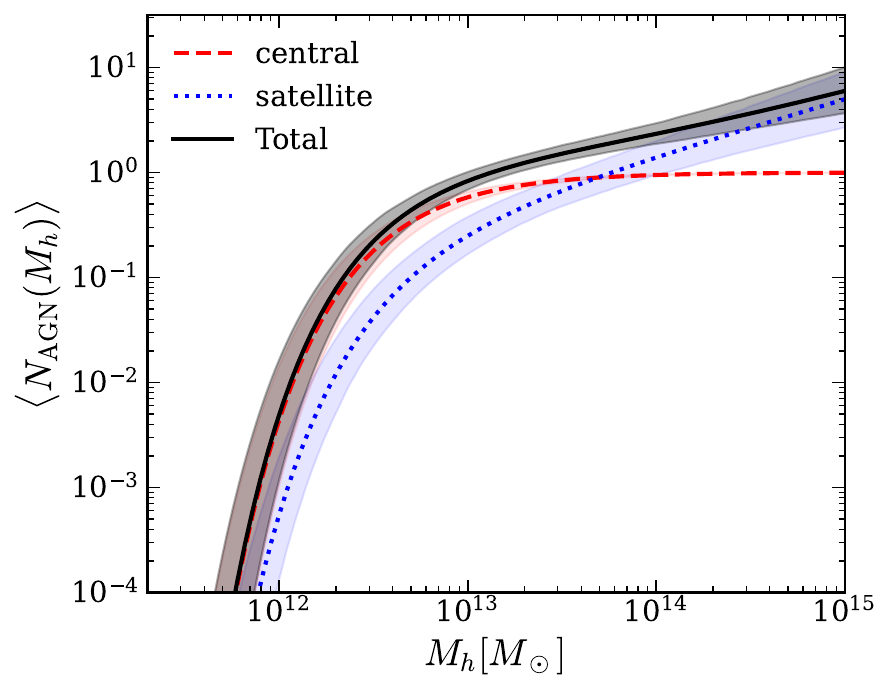}
    \caption{The best-fit mean occupation function (MOF) of eRASS1 X-ray AGN sample. The solid curves show the best-fit central (dashed red), satellite (dotted blue) and total (solid black) HOD profiles. The shaded regions corresponds to the $1\sigma$ ($16$th to $84$th percentile) systematic error envelopes that are derived from the MCMC parameter chains.}
    \label{fig:HOD model}
\end{figure}

Fig. \ref{fig:HOD model}, shows the mean X-ray AGN halo occupation obtained from the best fitting HOD parameters. The central AGN occupation increases smoothly with halo mass and saturates to unity at high mass end. On the other hand, the satellite AGN occupation is neglibile at lower mass haloes but increases monotonically following the adopted power-law form. The shaded regions show the 68\% credible intervals of the inferred mean occupation functions.

\subsection{Comparison of the model with the Observed Auto- and Cross-Power Spectra}
\label{sec: model_ps_vs_data}

Fig.~\ref{fig:ps_model_vs_data} compares the measured angular power spectra, with the best-fit halo model for the eRASS1 AGN
auto-correlation (left) and the eRASS1~$\times$~LS10 cross-correlation (right). Both curves
are computed from a single AGN HOD, with $\log M_{\min}=12.73^{+0.10}_{-0.11}$, $\log M_1=13.68^{+0.32}_{-0.26}$, and $\alpha_{\rm sat}=0.53^{+0.12}_{-0.14}$, obtained by fitting the two data sets simultaneously, while the
galaxy HOD is held fixed.

The goodness of fit is quantified using the reduced chi-squared statistic, $\chi_\nu^2=\chi^2/\nu$, where $\chi^2$ is calculated from the
uncertainty-weighted residuals across the fitted multipole bins and
$\nu=N_{\rm bins}-N_{\rm par}$ is the number of degrees of freedom. We find $\chi_\nu^2=3.43$ for the joint fit, compared with $3.09$ and $4.41$ for the auto- and cross-correlation spectra, respectively.

In both spectra, the model reproduces the overall shape of the signal. On large scales
($\ell\lesssim300$) the two-halo term dominates, peaking at $D_\ell\approx0.03$ near
$\ell\sim200$, while on smaller scales ($\ell\gtrsim300$) the one-halo term takes over and
sets the steep rise of the power. The one- and two-halo contributions are equal at
$\ell\approx300$ in both the auto- and the cross-correlation.

For the auto-correlation, the residuals lie within $2\sigma$ over most of the range. The cross-correlation is less well described. The data lie systematically above the model in the transition region,
$200\lesssim\ell\lesssim600$, by up to $\sim4\sigma$ at $\ell\approx400$, and individual
bins at $\ell\approx20$ and $\ell\approx2000$ lie $\sim3\sigma$ below it. The excess at
intermediate scales coincides with the one-halo to two-halo transition, where the halo model is least accurate, so it may reflect the simplified treatment of this regime or any additional
physics not included in the AGN HOD.
However, we cannot rule out that part of the excess is
due to bin-to-bin correlations, which are neglected in our Gaussian-covariance. Although $\chi^2_\nu>1$ for both spectra, the joint-fit provides a good overall description of the observed trends.

\subsection{Derived Parameters}

\begin{figure}
    \centering
    \includegraphics[width=\linewidth]{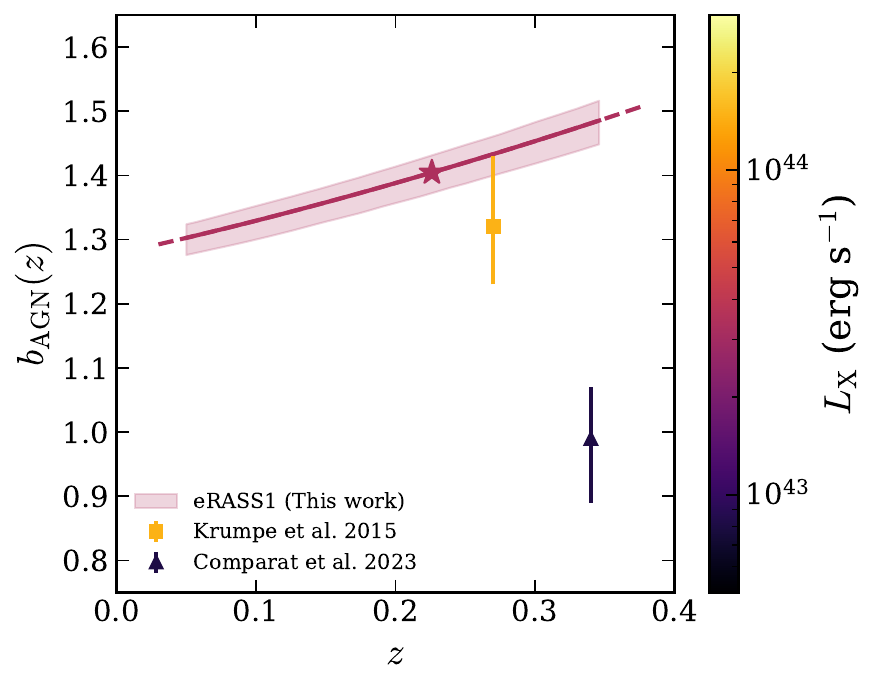}
        \caption{Effective large-scale halo bias of X-ray AGNs as a function of redshift. The solid line and shaded region show our best-fit model and its $1\sigma$ uncertainty. For comparison, we show earlier results from \citet[square]{Krumpe15} and \citet[triangle]{Comparat23}}
    \label{fig:agn_bias}
\end{figure}
\begin{figure}
    \centering
    \includegraphics[width=\linewidth]{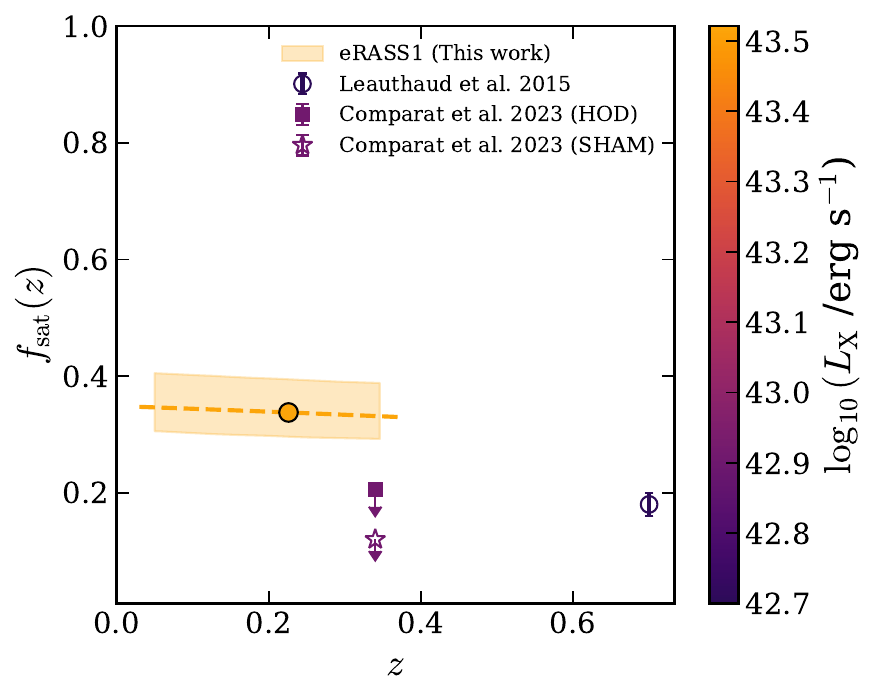}
    \caption{Satellite fraction of the X-ray AGN sample as a function of redshift. The solid line and shaded region show our best-fit HOD model curve and its $1\sigma$ uncertainty. For comparison, we show earlier results from \citet[][star]{Comparat23} obtained via sub-halo abundance matching, \citet[][square]{Comparat23} derived from an alternative HOD framework, and \citet[][open circle]{Leauthaud15}.}
    \label{fig:agn_fsat}
\end{figure}
We derive the AGN satellite fraction, AGN bias, and X-ray AGN duty cycle from the MCMC posterior distribution of the HOD parameters at median redshift($z \sim 0.226$) of the AGN sample.  

The AGN bias calculated using Equation (\ref{eq: bias}) gives $1.40^{+0.03}_{-0.03}$. Figure~\ref{fig:agn_bias} compares the effective large-scale halo bias predicted by our best-fit HOD model with previous measurements from \citet{Krumpe15} and \citet{Comparat23}. Our results are consistent with those of \citet{Krumpe15} (within the uncertainties), who derived the AGN bias using data from the ROSAT All-Sky Survey (RASS). On the other hand, the value reported by \citet{Comparat23} is lower than our measurement.

Using Equation (\ref{eq: satellite_fraction}), we calculate that, $0.34^{+0.06}_{-0.04}$ among the AGNs are satellites. We also compare our derived satellite fraction with the measurements reported in literature. Fig. \ref{fig:agn_fsat} shows the satellite fraction among X-ray AGNs plotted against redshift. \citet{Comparat23} reports the upper limits for satellite fraction of X-ray AGNs detected in eFEDS, estimated using two different approaches(halo occupation (square) and sub-halo abundance matching (star)). \citet{Leauthaud15} reports the satellite fraction of X-ray AGNs detected in COSMOS field (open circle) using mock catalogues. We notice that the representative luminosities of the two above mentioned measurements are lower than that of our eRASS1 AGN sample and we report a higher satellite fraction.

The clustering amplitude is independent of the overall HOD normalisation, so we obtain the
AGN duty cycle $f_{\rm duty}$ by requiring the HOD-predicted number density of AGN to match
the observed one (Sect.~\ref{sec: param_estimation}). We find
$f_{\rm duty}=0.014^{+0.006}_{-0.002}$, i.e.\ roughly 1.5\% of halos of mass $M\gtrsim M_{\rm min}$ host an AGN with $f_{0.5\text{--}2\,{\rm keV}}>5\times10^{-14}\,{\rm erg\,s^{-1}\,cm^{-2}}$
at a given time,
over $0.05<z<0.35$. The uncertainty is the 16th--84th percentile range obtained by
propagating the joint HOD posterior; the Poisson error on the observed source count is
negligible in comparison.

\section{Discussion}
\label{sec: Discussion}
\subsection{Linear Bias \& Satellite Occupation}
The linear bias of $b_{\rm AGN}=1.40\pm0.03$ obtained from our HOD measurements indicate that X-ray active galactic nuclei (AGNs) at these redshifts, preferentially occupy moderate-to-high mass dark matter halos (DMHs). This value is in agreement with previous clustering measurements of X-ray-selected broad-line AGNs in similar redshift ranges. Specifically, \citet{Krumpe23} reported a linear bias of $b=1.37_{-0.12}^{+0.13}$ for a sample of X-ray-selected broad-line AGNs at $0.44<z<0.64$. It is also consistent with the bias of $1.30\pm0.09$, and with the values of $1.32\pm0.08$ measured by \citet{Miyaji11} and \citet{Krumpe15} for RASS broad-line AGNs at $0.16<z<0.36$.

Our bias value is noticeably higher than those reported for  similar redshift soft X-ray samples, such as the eROSITA eFEDS sample from \citet{Comparat23}, which yielded a lower bias of $b(z=0.34)=0.99_{-0.10}^{+0.08}$. This discrepancy could be largely due to observational selection effects; while our sample is essentially flux-limited and biased towards more luminous broad-line systems, the eFEDS sample has even lower soft X-ray luminosities extending upto  $\sim 8.1 \times 10^{42}\ \rm erg\ s^{-1}$ and lower-mass halos. As discussed by \citet{Leauthaud15} and \citet{Krumpe15}, any cuts on host galaxy properties (such as stellar mass or magnitude limits required for spectroscopic redshifts) implicitly shift the median host halo mass of the sample, because more massive/luminous host galaxies naturally inhabit more massive DMHs.

Our HOD model yields a satellite fraction of $f_{\mathrm{sat}} \sim 34\%$. Although this value is higher than those typically reported in soft X-ray AGN studies (e.g., $f_{\mathrm{sat}} \approx 18\%$ in the COSMOS field at $z<1$; \citealt{Leauthaud15}, and $f_{\mathrm{sat}} < 20.6\%$ in eFEDS; \citealt{Comparat23}), it is consistent with estimates for the general inactive galaxy population at similar halo masses ($\approx 30$--$40\%$; \citealt{Zehavi11}). The satellite fraction obtained from our joint fit is also higher than that inferred for LS10 galaxies using the same halo model ($f_{\mathrm{sat}} = 20.5\%$ for the $\log M_*>11$ sample; \citealt{Comparat25}). As illustrated in Fig~\ref{fig:MCMC cross posterior}, the auto- and cross-correlation measurements constrain the HOD parameters $\alpha_{\rm sat}$ and $M_1$ over different ranges. The joint fit yields intermediate constraints on these parameters, leading to a satellite fraction that reflects the combined constraints from both measurements.

\subsection{Duty Cycle}
We obtain an effective duty cycle of $f_{\rm duty}=0.0144^{+0.0061}_{-0.0023}$, defined as the ratio of the observed number of AGN with $S_{X,0.5\text{--}2\,{\rm keV}}>5\times10^{-14}\,{\rm erg\,s^{-1}\,cm^{-2}}$ at $0.05<z<0.35$ to the number predicted by the HOD (Sect.~\ref{sec: param_estimation}). About $1.4\%$ of the potential hosts therefore contain an AGN above our flux limit at a given time. This value is degenerate with the black hole occupation fraction and the completeness of the sample, so it is an effective duty cycle for this flux limit, not the intrinsic fraction of time spent active. For our flux limit it corresponds to AGN of moderate X-ray luminosity ($L_{0.5\text{--}2\,{\rm keV}}\sim10^{41.5}$--$10^{43.3}\,{\rm erg\,s^{-1}}$ over the redshift range).

Our estimate of the duty cycle is lower, by a factor of about 2, than the active fraction $f_A\simeq0.028$ ($2.8\%$) found by \citet{Leauthaud15} for moderate-luminosity obscured AGN at $z<1$, and higher, by a factor of about 14, than the $\simeq10^{-3}$ ($0.1\%$) estimated by \citet{Krumpe15} for a broad-line AGN sample at $z\sim0.53$. These studies differ from ours in flux limit, redshift range, AGN type and in how the duty cycle is defined, so the numbers
are not directly comparable. Our value lies between the two, which is consistent with the observed active fraction depending strongly on the flux limit and on whether obscured AGN are included. The uncertainty is the 16th--84th percentile range from the joint HOD posterior; the Poisson error on the observed count is negligible. The asymmetric error arises because $f_{\rm duty}$ varies inversely with the predicted AGN number, which is smallest for low-$M_1$ and low-$\alpha_{\rm sat}$ samples.
\subsection{HOD Model Comparison}

\begin{figure}
    \centering
    \includegraphics[width=1\linewidth]{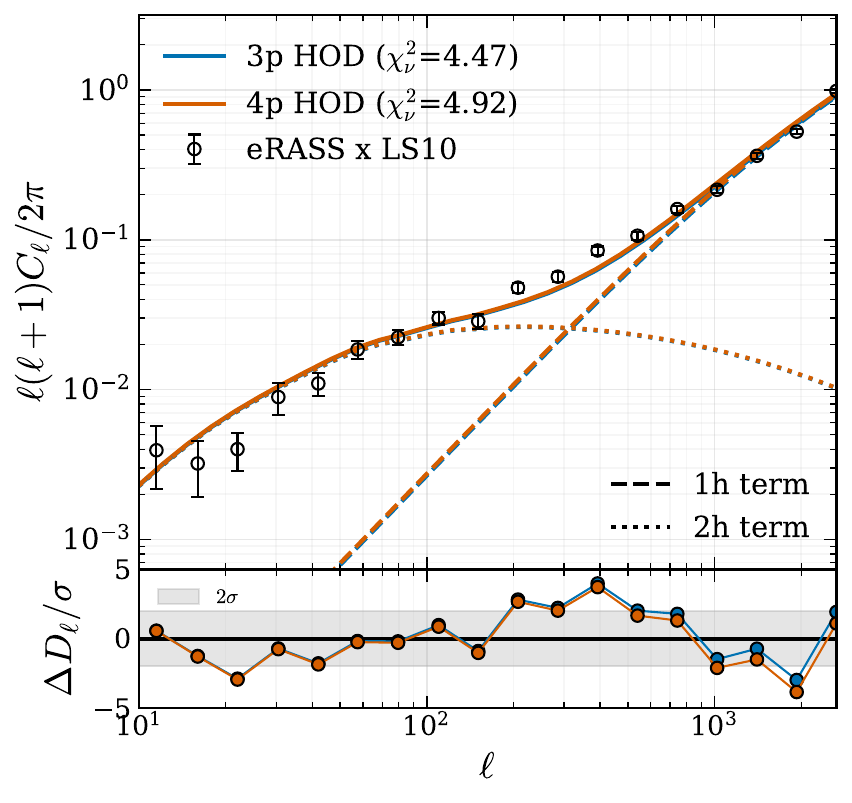}
    \caption{Comparing the clustering predictions from the 4-parameter and 3-parameter HOD models with the joint fit from eRASS1 AGN auto-correlation and eRASS1-LS10 cross-correlation measurements. (\textit{Top panel}): Measured eRASS1 $\times$ LS10 angular cross-power spectrum (black open circles) compared to the best-fit HOD joint-fit model using 3-parameter and 4-parameter HOD (solid lines). The constituent two-halo and one-halo terms are shown as dotted and dashed lines, respectively. (\textit{Bottom panel}): The circles show the residuals between the data and the model, normalized by the measurement uncertainty. The shaded region indicates the $2\sigma$ interval.}
    \label{fig:Dl_3p_4p}
\end{figure}

\begin{figure}
    \centering
    \includegraphics[width=1\linewidth]{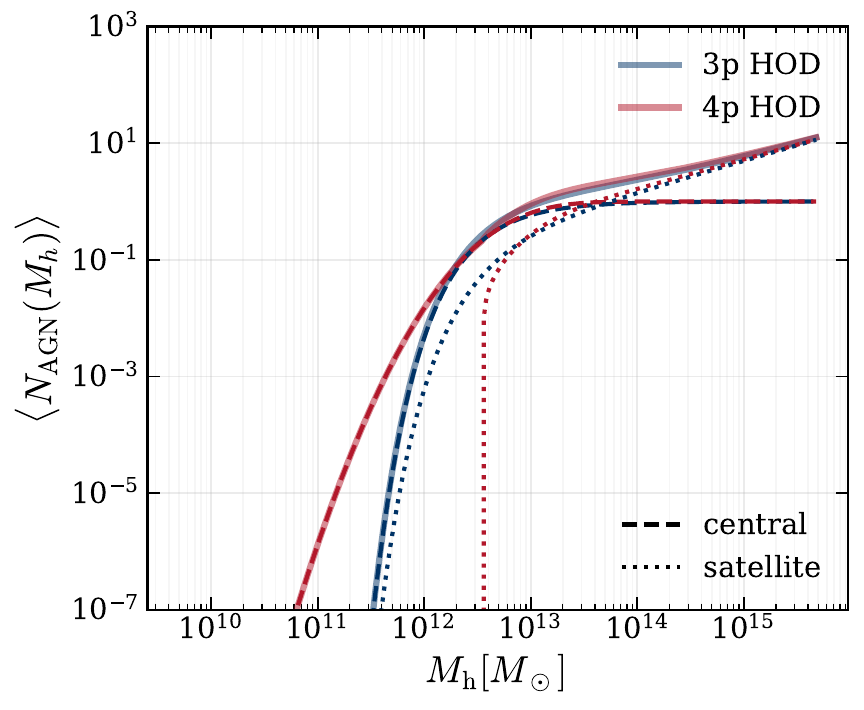}
    \caption{Comparison between the 4-parameter and 3-parameter HOD models. The red and blue colors are assigned to mean occupation function (MOF) of the 4-parameter and 3-parameter HOD models. Solid curves denote the total MOF, dashed curves represents the central occupation and dotted curves show the satellite occupation in both cases. }
    \label{fig:HOD_3p_4p}
\end{figure}

In Appendix~\ref{sec: AppendixA}, we show the posterior distribution of a 4-parameter HOD model for eRASS1 X-ray AGNs as well. We compare the angular cross-power spectrum predictions between the 4-parameter and 3-parameter HOD models in Fig.~\ref{fig:Dl_3p_4p}. Clearly, both model predictions match except for slight deviations at high $\ell$ ($\ell \gtrsim 1000$). One major difference in the two models is that the 3-parameter HOD model does not have a characteristic transition width $\sigma_{\log M}$ around $M_{\rm min}$, because of which we see in Fig~\ref{fig:HOD_3p_4p} that the central occupation shows a broader transition in 4-parameter HOD compared to the 3-parameter HOD. The 3-parameter HOD model does not have a characteristic cut-off mass for satellite AGNs compared to the 4-parameter HOD ($M_0$), due to which the satellite occupation for both models for large halo masses. The constraints on satellite slope for both the HOD models are very similar, which is expected. In Appendix~\ref{sec:hod_mapping}, we show a heuristic comparison between these two models.

\section{Conclusion}
\label{sec: conclusion}
We present the halo occupation constraints on X-ray selected AGNs detected in the first data release of eROSITA All Sky Survey covering the western hemisphere, based on X-ray AGN auto-correlations and cross-correlation with LS10 galaxies. In this work, we measured the angular cross-correlation power spectrum between eRASS1 X-ray AGNs and LS10 galaxies and interpret the signal using three-parameter halo occupation distribution model. Our main conclusions are summarized below:

\begin{enumerate}
    \item The angular power spectra constrain all three AGN HOD parameters, with $\log M_{\min}$ determined best. The satellite slope is shallower than for galaxies,
    $\alpha_{\rm sat}=\,$0.53$^{+0.12}_{-0.14}$ compared with $\alpha_{\rm sat}\approx1.1$--$1.3$ for stellar-mass-selected galaxies \citep{Comparat25}, in agreement with the value measured for X-ray AGN by \citet{Comparat23}.The auto- and cross-correlation favour different values of \(\alpha_{\rm sat}\), leading to a joint posterior that reflects the combined constraints from both measurements.
    \item The linear bias of eRASS1 X-ray AGNs, measured using the best-fit HOD model, is $b_{\rm AGN}=1.40\pm0.03$, in good agreement with the measurement of \citet{Krumpe15} for RASS AGNs. In contrast, the measurement of \citet{Comparat23} yields a lower bias.

    \item Our best-fit HOD model suggests that a substantial fraction of eRASS1 X-ray AGNs are satellites, with $f_{\rm sat}\sim34\%$. However, this result should be interpreted with caution, as reliable constraints on the satellite fraction from HOD modelling are limited by modelling uncertainties, as discussed by \citet{Leauthaud15}.

    \item Our estimated AGN duty cycle ($f_{\rm duty} =0.0144^{+0.0061}_{-0.0023}$) derived from the best-fit HOD angular number density is in agreement with the results of \citet{Georgakakis19} based on the MultiDark-Planck 2 (MDPL2) simulations for active nuclei at the typical X-ray luminosities and median redshift of our sample.

\end{enumerate}

To conclude, our joint HOD analysis of the auto- and cross-angular power spectra of eROSITA X-ray AGNs and LS10 galaxies provides constraints on the connection between X-ray AGNs and their host dark matter halos. Future studies with larger eROSITA AGN samples across multiple redshift bins and additional galaxy tracers can be helpful to test detailed HOD modelling as well as to explore the redshift dependent evolution of the HOD parameters.


\begin{acknowledgements}
We are grateful to Dr.\ Shadab Alam and Dr.\ Johan Comparat for many insightful discussions and for their constructive guidance throughout this work. We also thank Dr.\ Mara Salvato and the eROSITA-DE team for patient and helpful clarifications regarding the eRASS1 AGN counterpart catalogue \citep{Salvato25}. SM acknowledges support of the Department of Atomic Energy under Project Identification Number RTI-4012 and RTI-4013.\par\smallskip \\

This work is based on data from eROSITA, the soft X-ray instrument aboard SRG, a joint Russian-German science mission supported by the Russian Space Agency (Roskosmos), in the interests of the Russian Academy of Sciences represented by its Space Research Institute (IKI), and the Deutsches Zentrum für Luft- und Raumfahrt (DLR). The SRG spacecraft was built by Lavochkin Association (NPOL) and its subcontractors, and is operated by NPOL with support from the Max Planck Institute for Extraterrestrial Physics (MPE). The development and construction of the eROSITA X-ray instrument was led by MPE, with contributions from the Dr. Karl Remeis Observatory Bamberg \& ECAP (FAU Erlangen-Nuernberg), the University of Hamburg Observatory, the Leibniz Institute for Astrophysics Potsdam (AIP), and the Institute for Astronomy and Astrophysics of the University of Tübingen, with the support of DLR and the Max Planck Society. The Argelander Institute for Astronomy of the University of Bonn and the Ludwig Maximilians Universität Munich also participated in the science preparation for eROSITA.The eROSITA data shown here were processed using the eSASS software system developed by the German eROSITA consortium. \par\smallskip\\

The Legacy Surveys consist of three individual and complementary projects: the Dark Energy Camera Legacy Survey (DECaLS; Proposal ID \#2014B-0404; PIs: David Schlegel and Arjun Dey), the Beijing-Arizona Sky Survey (BASS; NOAO Prop. ID \#2015A-0801; PIs: Zhou Xu and Xiaohui Fan), and the Mayall z-band Legacy Survey (MzLS; Prop. ID \#2016A-0453; PI: Arjun Dey). DECaLS, BASS and MzLS together include data obtained, respectively, at the Blanco telescope, Cerro Tololo Inter-American Observatory, NSF’s NOIRLab; the Bok telescope, Steward Observatory, University of Arizona; and the Mayall telescope, Kitt Peak National Observatory, NOIRLab. Pipeline processing and analyses of the data were supported by NOIRLab and the Lawrence Berkeley National Laboratory (LBNL). The Legacy Surveys project is honored to be permitted to conduct astronomical research on I’oligam Du’ag (Kitt Peak), a mountain with particular significance to the Tohono O’odham Nation.

NOIRLab is operated by the Association of Universities for Research in Astronomy (AURA) under a cooperative agreement with the National Science Foundation. LBNL is managed by the Regents of the University of California under contract to the U.S. Department of Energy.

This project used data obtained with the Dark Energy Camera (DECam), which was constructed by the Dark Energy Survey (DES) collaboration. Funding for the DES Projects has been provided by the U.S. Department of Energy, the U.S. National Science Foundation, the Ministry of Science and Education of Spain, the Science and Technology Facilities Council of the United Kingdom, the Higher Education Funding Council for England, the National Center for Supercomputing Applications at the University of Illinois at Urbana-Champaign, the Kavli Institute of Cosmological Physics at the University of Chicago, Center for Cosmology and Astro-Particle Physics at the Ohio State University, the Mitchell Institute for Fundamental Physics and Astronomy at Texas A\&M University, Financiadora de Estudos e Projetos, Fundacao Carlos Chagas Filho de Amparo, Financiadora de Estudos e Projetos, Fundacao Carlos Chagas Filho de Amparo a Pesquisa do Estado do Rio de Janeiro, Conselho Nacional de Desenvolvimento Cientifico e Tecnologico and the Ministerio da Ciencia, Tecnologia e Inovacao, the Deutsche Forschungsgemeinschaft and the Collaborating Institutions in the Dark Energy Survey. The Collaborating Institutions are Argonne National Laboratory, the University of California at Santa Cruz, the University of Cambridge, Centro de Investigaciones Energeticas, Medioambientales y Tecnologicas-Madrid, the University of Chicago, University College London, the DES-Brazil Consortium, the University of Edinburgh, the Eidgenossische Technische Hochschule (ETH) Zurich, Fermi National Accelerator Laboratory, the University of Illinois at Urbana-Champaign, the Institut de Ciencies de l’Espai (IEEC/CSIC), the Institut de Fisica d’Altes Energies, Lawrence Berkeley National Laboratory, the Ludwig Maximilians Universitat Munchen and the associated Excellence Cluster Universe, the University of Michigan, NSF’s NOIRLab, the University of Nottingham, the Ohio State University, the University of Pennsylvania, the University of Portsmouth, SLAC National Accelerator Laboratory, Stanford University, the University of Sussex, and Texas A\&M University.

BASS is a key project of the Telescope Access Program (TAP), which has been funded by the National Astronomical Observatories of China, the Chinese Academy of Sciences (the Strategic Priority Research Program “The Emergence of Cosmological Structures” Grant \# XDB09000000), and the Special Fund for Astronomy from the Ministry of Finance. The BASS is also supported by the External Cooperation Program of Chinese Academy of Sciences (Grant \# 114A11KYSB20160057), and Chinese National Natural Science Foundation (Grant \# 12120101003, \# 11433005).

The Legacy Survey team makes use of data products from the Near-Earth Object Wide-field Infrared Survey Explorer (NEOWISE), which is a project of the Jet Propulsion Laboratory/California Institute of Technology. NEOWISE is funded by the National Aeronautics and Space Administration.

The Legacy Surveys imaging of the DESI footprint is supported by the Director, Office of Science, Office of High Energy Physics of the U.S. Department of Energy under Contract No. DE-AC02-05CH11231, by the National Energy Research Scientific Computing Center, a DOE Office of Science User Facility under the same contract; and by the U.S. National Science Foundation, Division of Astronomical Sciences under Contract No. AST-0950945 to NOAO.
\end{acknowledgements}


\bibliographystyle{aa}
\bibliography{references}


\appendix
\section{Constraints on the Four-Parameter HOD Model}

\label{sec: AppendixA}
We perform a joint fit of the AGN auto-correlation and AGN--galaxy cross-correlation power spectrum measurements described in Section~\ref{sec: cross-measurements} and constrain the four-parameter HOD model of \citet{Zheng05}, parameterized as,
\begin{align}
    \langle N_{\mathrm{AGN,cen}} \rangle &= \frac{1}{2} \left[ 1 + \mathrm{erf} \left( \frac{\log M - \log M_{\mathrm{min}}}{\sigma_{\log M}} \right) \right] 
    \label{eq:AGN_HOD_central_4p} \\
    \langle N_{\mathrm{AGN,sat}} \rangle &= \langle N_{\mathrm{AGN,cen}} \rangle \left( \frac{M - M_0}{M_{\mathrm{sat}}} \right)^{\alpha_{\mathrm{sat}}} 
    \label{eq:AGN_HOD_satellite_4p}
\end{align}
where $M_0 = 0.1 M_1$.

The parameters have meanings similar to those in the three-parameter HOD model. $M_{\rm min}$ is the minimum mass of the dark halo at which the central occupation probability becomes 50\%. $\sigma_{\log M}$ describes the width of the transition in the mean central occupation from zero to one. A small $\sigma_{\log M}$ means a sharp, nearly step-like mass threshold for hosting a central AGN, while a large $\sigma_{\log M}$ means central AGN are spread over a wide range of halo masses. $M_0$ is the halo mass below which no satellite AGNs are hosted. $M_1$ is the halo mass required to host one satellite galaxy, and $\alpha_{\rm sat}$ is the power-law slope of the mass dependence of the satellite term.

\begin{figure}[h]
    \centering
    \includegraphics[width=\linewidth]{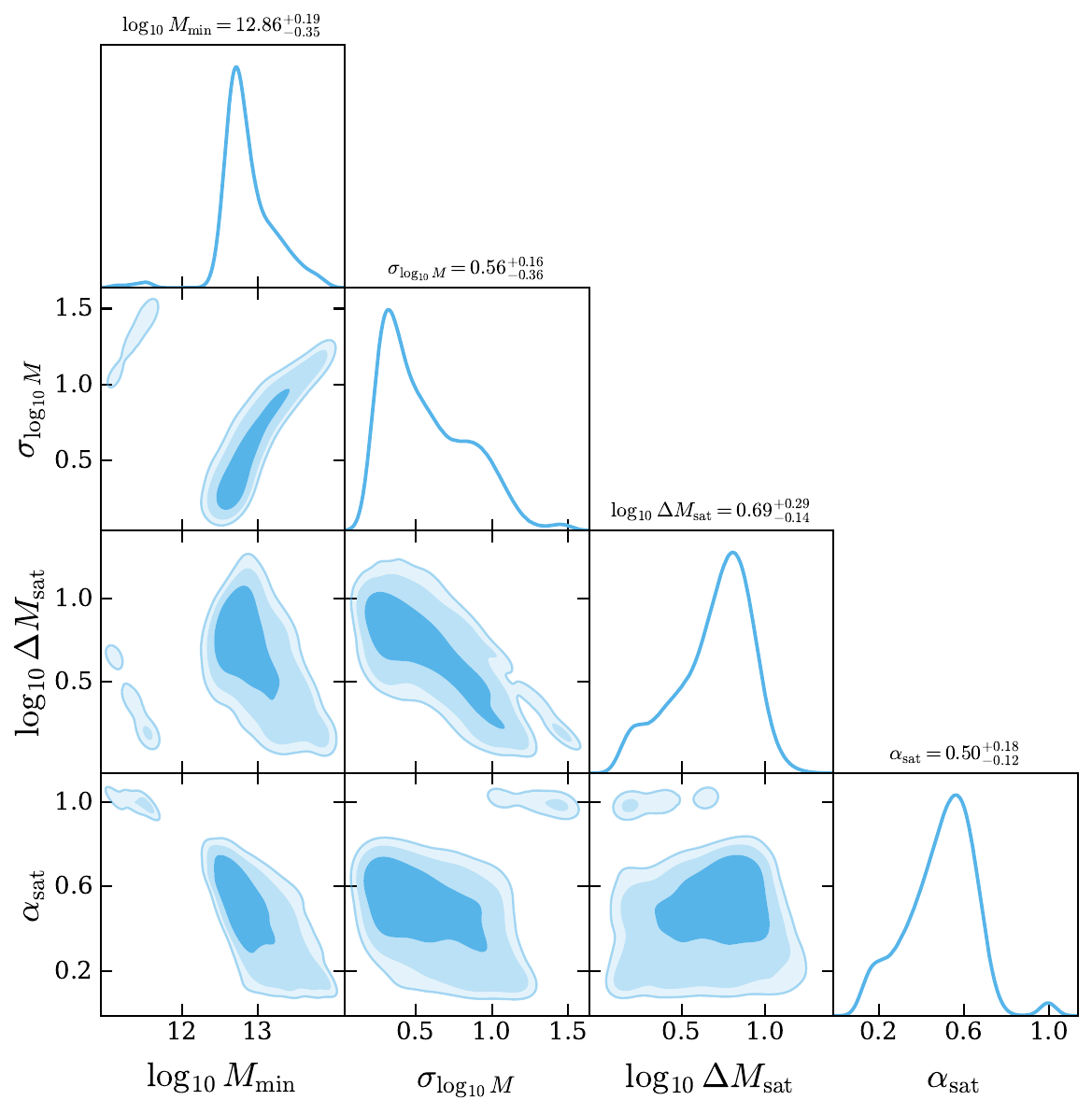}
    \caption{Posterior probability distributions and parameter constraints for the four parameter X-ray AGN HOD model obtained from a joint fit to the AGN auto-power spectrum and the AGN--galaxy cross-power spectrum. The diagonal panels show the marginalized 1D posteriors for each parameter ($\log M_{\rm min}$, $\sigma_{\log M}$, $\log \Delta M_{\rm sat}$, and $\alpha_{\rm sat}$). The values quoted above each panel are the medians, with uncertainties given by the 16th and 84th percentiles. The off-diagonal panels show the 2D joint posteriors, with contours enclosing the 68\%, 95\%, and 99\% credible regions.}
    \label{fig:4p_posterior}
\end{figure}

Figure~\ref{fig:4p_posterior} shows the posterior distributions of the four HOD parameters.  While $\sigma_{\log M}$ and $\log_{10}\Delta M_{\rm sat}$ remain poorly constrained, the remaining parameters, $\log M_{\rm min}$ and $\alpha_{\rm sat}$, are constrained by the data.  

\section{A heauristic comparison between 3-parameter and 4-parameter HOD models}
\label{sec:hod_mapping}

To compare parameters between the 3-parameter HOD model (Eq.~\ref{eq:AGN_HOD_central}--\ref{eq:AGN_HOD_satellite}) and the 4-parameter HOD model (Eqs.~\ref{eq:AGN_HOD_central_4p}--\ref{eq:AGN_HOD_satellite_4p}), we establish an analytical mapping by matching their occupation functions at key points.

\subsection{Central Occupation}
The 4-parameter central occupation reaches 50\% probability at $M = M_{\mathrm{min}}$. Equating $\langle N_{\mathrm{cen}}(M_{\mathrm{min}})\rangle = 0.5$ for the 3-parameter model gives,
\begin{equation}
M_{\mathrm{min}}^\prime = (\ln 2)\, M_{\mathrm{min}}.
\end{equation}
Comparing the derivatives (slopes) of both central occupation functions at $M = M_{\mathrm{min}}$ gives an effective transition width for the 3-parameter model:
\begin{equation}
\sigma_{\log M} = \frac{2}{\sqrt{\pi} \ln 2 \ln 10} \approx 0.707.
\end{equation}

\subsection{Satellite Occupation}
In the high-mass limit ($M \gg M_0$), the 4-parameter satellite factor $(M - M_0)/M_{\mathrm{sat}}$ asymptotically approaches $M / M_{\mathrm{sat}}$. Comparing this to the 3-parameter form $(M/M_1)^\alpha$ yields the high-mass equivalence:
\begin{equation}
M_1 \approx M_{\mathrm{sat}} = M_{\mathrm{min}} + \Delta M_{\mathrm{sat}}.
\end{equation}


\end{document}